\documentclass[11pt,a4paper]{article}

\usepackage[T1]{fontenc}
\usepackage[utf8]{inputenc}
\usepackage{lmodern,microtype}
\usepackage[hmargin=2.55cm,top=2.35cm,bottom=2.35cm]{geometry}
\usepackage{amsmath,amssymb,mathtools,bm}
\usepackage{graphicx,booktabs}
\usepackage[font=small,labelsep=period,labelfont=it]{caption}
\usepackage[numbers,sort&compress]{natbib}
\usepackage{xcolor}
\usepackage[colorlinks=true,allcolors=blue]{hyperref}
\newcommand{\doi}[1]{\href{https://doi.org/#1}{\nolinkurl{#1}}}
\usepackage{cleveref}
\crefname{equation}{Eq.}{Eqs.}
\Crefname{equation}{Equation}{Equations}
\crefname{section}{Sec.}{Secs.}
\Crefname{section}{Section}{Sections}
\crefname{figure}{Fig.}{Figs.}
\Crefname{figure}{Figure}{Figures}
\crefname{table}{Table}{Tables}
\Crefname{table}{Table}{Tables}
\numberwithin{equation}{section}
\hypersetup{
  linkcolor=blue, citecolor=blue, urlcolor=blue, filecolor=blue, menucolor=blue, runcolor=blue,
  pdftitle={Adiabatic Barometric Profiles from Isentropic Hydrostatic Equilibrium},
  pdfauthor={Rafael Grossi Rodrigues, Maikel Yusat Ballester Furones, Ilya L. Shapiro, Slava G. Turyshev},
  pdfkeywords={hydrostatic equilibrium, barometric formula, polytropic gas, specific enthalpy}
}

\newcommand{\dd}{\mathrm{d}}
\newcommand{\e}{\mathrm{e}}
\newcommand{\kb}{k_{\mathrm B}}

\newcommand{\grad}{\boldsymbol{\nabla}}

\newcommand{\eff}{\mathrm{eff}}
\newcommand{\cf}{\mathrm{cf}}
\newcommand{\gr}{\mathrm{gr}}

\title{\textbf{Adiabatic Barometric Profiles from Isentropic Hydrostatic Equilibrium}}
\author{
  Rafael Grossi Rodrigues\textsuperscript{1}, Maikel Yusat Ballester Furones\textsuperscript{1},\\
  Ilya L. Shapiro\textsuperscript{1}, and Slava G. Turyshev\textsuperscript{2}\\[1.8mm]
  \small \textsuperscript{1}Departamento de Física, Instituto de Ciências Exatas,\\[-1pt]
  \small Universidade Federal de Juiz de Fora, Juiz de Fora, MG, Brazil\\[0.6mm]
  \small \textsuperscript{2}Jet Propulsion Laboratory, California Institute of Technology,\\[-1pt]
  \small Pasadena, California 91109-8099, USA
}
\date{}

\begin{document}
\maketitle

\begin{abstract}
We revisit the barometric profiles of a hydrostatic ideal gas under the
assumption of global isentropy. An individual parcel can evolve
adiabatically even when the surrounding atmosphere has an entropy
gradient. For a polytropic equation of state with a spatially
constant polytropic parameter, the hydrostatic equation can be
integrated in terms of the specific enthalpy in any prescribed
conservative potential. At fixed base pressure and temperature, the
isentropic and isothermal profiles provide sharp pressure bounds for
dry gas of constant heat capacities. The lower bound holds if the
gas cools no faster than the dry adiabat. The upper bound holds if
temperature nowhere exceeds its base value. In constant gravity their separation is greatest at
the density crossing. For $\gamma=7/5$ it reaches $8.54\%$ of the
base pressure at $1.79$ base scale heights. In a rotating point-mass
field the equatorial potential barrier sets an upper limit on the
enthalpy of a confined gas. The shape of the supporting surface sets
a separate lower limit for the gas to cover every latitude.
Saturated parcel ascent and a relativistic gas with a varying
adiabatic index illustrate which parts of the construction depend
on the thermodynamic closure.

\end{abstract}

\noindent\textbf{Keywords:} hydrostatic equilibrium; barometric formula;
polytropic gas; isentropic fluid; gravitational potential; rotating
fluids; Reduced Relativistic Gas.

\section{Introduction}
\label{sec:introduction}

The standard isothermal barometric distribution describes the
equilibrium pressure of a gas in a prescribed gravitational field
\cite{berberan}. For a constant temperature and a conservative
potential $\Psi(\bm x)$, it has the familiar exponential form. A
vertically displaced parcel of unsaturated air cools as it expands,
and the dry adiabatic lapse rate provides a useful local reference
for this temperature variation \citep[pp.~97--99]{matveev}. Inferring an
atmospheric pressure profile from that parcel law requires a further
assumption about the entropy distribution of the surrounding gas.

For a fixed mass of ideal gas with constant heat capacities, a
reversible adiabatic transformation obeys
\begin{equation}
   PV^\gamma=\mathrm{constant},\qquad \gamma=c_p/c_v .
   \label{eq:parcel-adiabat}
\end{equation}
Here $V$ is the parcel volume and $c_p,c_v$ are the heat capacities
per unit mass. Different parcels can conserve different values of
$P/\rho^\gamma$ as they move through the same atmosphere. For an ideal
gas of fixed composition, a globally isentropic configuration obeys
\begin{equation}
   P=K\rho^\gamma,\qquad K=\mathrm{constant}
   \label{eq:polytropic-eos}
\end{equation}
with one $K$ throughout the fluid. This stronger condition closes the
hydrostatic equation even when the temperature is unknown.

Two physical processes motivate these limiting profiles. Vigorous
convection can mix the entropy of dry gas through a layer, bringing
the squared buoyancy frequency $N^2$ close to zero. This is the
convective equilibrium described by William Thomson, later Lord
Kelvin, in a paper read in 1862 \cite{thomson1865}. In a quiescent gas, thermal
conduction with no imposed heat flux tends to erase temperature
gradients, giving the Newtonian isotherm.\footnote{In a static
relativistic field the corresponding thermal equilibrium has uniform
redshifted temperature $TA$, where $A$ is the gravitational lapse
\cite{tolmanehrenfest}.} Radiation and incomplete
mixing can maintain other gradients. Whether either limiting profile
bounds the pressure in a particular layer depends on how temperature
varies through that layer.

Barometric laws for specified temperature gradients and variable
gravity are well established \cite{berberan,lente}, as are comparisons
of isothermal and dry adiabatic profiles with the standard atmosphere
\cite{ambaum,lente}. We ask what can be inferred with less information
about temperature. In a plane-parallel atmosphere, base pressure
measures the total weight above a unit area if the top pressure
vanishes. It leaves the height distribution of that weight
undetermined. At matched base pressure and temperature we derive
bounds on the pressure aloft and identify the level where the
limiting profiles differ most. The lower and upper bounds have
distinct temperature requirements, a distinction that matters in
a temperature inversion.

A second question concerns the extent of the gas. The enthalpy
integral is classical. We use its dependence on boundary data to
distinguish a finite atmosphere from a solution extending to infinity,
and closure of a rotating atmosphere from coverage of its solid base.
Comparing spherical and equipotential bases at fixed equatorial state
and spin isolates the role of the base geometry. Two examples probe
the thermodynamic assumptions behind the construction. Condensation
changes the mass and energy budget of a rising parcel. Relativistic
particle energies allow the adiabatic index to vary even at fixed
composition.

The parcel distinction in \cref{sec:introduction} leads to the
enthalpy integral and pressure bounds in \cref{sec:general}.
Sections~\ref{sec:constant-g}, \ref{sec:spherical} and \ref{sec:rotation} apply them to constant gravity, spherical gravity
and uniform rotation, respectively. \Cref{sec:lapse} derives the dry
and saturated parcel lapse rates, and \cref{sec:rrg} compares
relativistic equations of state at matched density and gravitational
lapse. \Cref{sec:discussion} interprets the pressure and confinement
results, and \cref{sec:conclusions} summarizes their range of
applicability.

\section{General hydrostatic formulation}
\label{sec:general}

We consider a static fluid in a prescribed conservative potential
$\Psi(\bm x)$, an energy per unit mass. We assume fixed chemical
composition, local thermodynamic equilibrium, and isotropic pressure.
For a gas with particle mass $m$ and number density $n$, the Newtonian
force balance and thermal equation of state are \cite{shapiromechanics}
\begin{equation}
 \grad P=-\rho\grad\Psi,\qquad P=n\kb T,\qquad \rho=mn .
 \label{eq:hydrostatic}
\end{equation}
The acceleration is $-\grad\Psi$. Along a displacement in the direction
of increasing potential, pressure decreases. The specific gas
constant $R=\kb/m$ gives
\begin{equation}
 P/\rho=RT .
 \label{eq:P-rho-T}
\end{equation}

For the globally isentropic model we take $\gamma>1$ constant in
\cref{eq:polytropic-eos}. If $\sigma$ denotes entropy per unit mass,
the ideal-gas entropy difference between two states is \cite{anselm}
\begin{equation}
  \sigma-\sigma_0
  = c_v\ln\!\left[\frac{P/P_0}{(\rho/\rho_0)^\gamma}\right].
  \label{eq:entropy}
\end{equation}
This gives a thermodynamic meaning to the spatial constancy of $K$.
For a simple compressible fluid, the specific enthalpy $w$ satisfies
$\dd w=T\,\dd\sigma+\dd P/\rho$. Together with
\cref{eq:hydrostatic}, this yields the more general identity
\begin{equation}
  \grad(w+\Psi)=T\grad\sigma .
  \label{eq:entropy-enthalpy}
\end{equation}
Along a common isentrope, the Gibbs relation reduces to
$\dd w=\dd P/\rho$. Taking the enthalpy datum at vacuum, which is
finite for this polytrope with $\gamma>1$, gives
\begin{align}
 w(P)&=\int_0^P\frac{\dd P'}{\rho(P')}
     =\int_0^\rho \gamma K{\rho'}^{\gamma-2}\,\dd\rho'
      \nonumber\\
     &=\frac{\gamma K}{\gamma-1}\rho^{\gamma-1}
      =\frac{\gamma}{\gamma-1}\frac{P}{\rho}=c_pT,
 \qquad c_p=\frac{\gamma R}{\gamma-1}.
 \label{eq:enthalpy-polytrope}
\end{align}
Dividing hydrostatic balance by $\rho$ and integrating gives
\begin{equation}
 w+\Psi=w_0+\Psi_0
 \label{eq:enthalpy-first-integral}
\end{equation}
on a connected region of uniform entropy. Each unit of potential
rise consumes the same amount of thermal enthalpy per unit mass. A
barotrope $\rho=\rho(P)$ also admits the pressure primitive
$\int^P\dd P'/\rho(P')$. Its identification with a change of
thermodynamic enthalpy requires the entropy term in
\cref{eq:entropy-enthalpy} to vanish.

Let $P_0,\rho_0,T_0$ be the state at a reference point $\bm{x}_0$.
The equilibrium state depends on the potential difference
$\phi=\Psi(\bm{x})-\Psi(\bm{x}_0)$. From \cref{eq:enthalpy-first-integral} the
remaining enthalpy fraction is
\begin{equation}
 \Theta(\bm x)=\frac{w}{w_0}=1-\frac{\phi}{w_0}
   =1-\frac{\gamma-1}{\gamma}\frac{m\phi}{\kb T_0}.
 \label{eq:enthalpy-fraction}
\end{equation}
The ideal-gas and polytropic equations of state imply
$T/T_0=(\rho/\rho_0)^{\gamma-1}$ and $P/P_0=(\rho/\rho_0)^\gamma$.
Eliminating the density gives the three profiles
\begin{equation}
 \frac{T}{T_0}=\Theta,\qquad
 \frac{\rho}{\rho_0}=\Theta^{1/(\gamma-1)},\qquad
 \frac{P}{P_0}=\left[1-
 \frac{\gamma-1}{\gamma}\frac{m\phi}{\kb T_0}\right]^{\gamma/(\gamma-1)} .
 \label{eq:general-pressure}
\end{equation}

In contact with vacuum, the fluid occupies the connected region
containing the base in which $\Theta>0$, subject to any solid boundary. At a free surface adjoining
vacuum, the potential rise equals $w_0$. A nonzero exterior pressure
terminates the solution where the pressures match.

At fixed base temperature, the limit $\gamma\to1$ recovers the
isothermal Boltzmann distribution. Put $b=\gamma/(\gamma-1)=c_p/R$
and $x=\phi/(RT_0)$, so that $\ln(P/P_0)=b\ln(1-x/b)$. For any
fixed, finite $x$, this expression tends to $-x$ as
$b\to\infty$. Hence
\begin{equation}
 \frac{P_{\rm iso}}{P_0}=\frac{n_{\rm iso}}{n_0}
 =\exp[-\phi/(RT_0)] .
 \label{eq:isothermal-limit}
\end{equation}
The isothermal pressure primitive is $RT_0\ln(P/P_0)$, which diverges
at vacuum. The isotherm consequently retains positive pressure at
every finite potential rise.

\paragraph{Pressure bounds at a prescribed potential rise.}
Now allow the entropy to vary. Follow a connected layer outward from
the base along a path on which $\phi$ increases. For a dry ideal gas
of fixed composition with positive temperature, hydrostatic balance gives
\begin{equation}
 \ln\frac{P(\phi)}{P_0}
   =-\int_0^\phi\frac{\dd\phi'}{R\,T(\phi')}.
 \label{eq:potential-pressure-integral}
\end{equation}
With the same base state, a warmer temperature profile throughout the
layer gives a larger pressure at its upper boundary. The isentropic and
isothermal profiles provide two separate comparisons.

If the gas nowhere cools faster than the dry adiabat,
$-\dd T/\dd\phi\leq 1/c_p$, integration from the base gives
$T(\phi)\geq T_{\rm ad}(\phi)=T_0-\phi/c_p$. Substitution in
\cref{eq:potential-pressure-integral} gives $P\geq P_{\rm ad}$
wherever $T_{\rm ad}>0$. This lower bound also holds through a
temperature inversion. Independently, if $T(\phi')\leq T_0$
throughout the layer, $P\leq P_{\rm iso}$. Temperature may rise
locally and still satisfy this upper-bound condition. When both
conditions hold, the pressure lies in the interval
\begin{equation}
 [1-x/b]_+^b\ \leq\ \frac{P(\phi)}{P_0}\ \leq\ \e^{-x},
 \qquad [y]_+\equiv\max(y,0),\quad
 x=\frac{\phi}{RT_0},\quad b=\frac{c_p}{R}.
 \label{eq:pressure-bounds}
\end{equation}
The isotherm attains the upper bound and the dry isentrope attains
the lower bound up to its free surface at $x=b$. For continuous
temperatures and $0<x<b$, equality at either endpoint requires
agreement with its limiting temperature profile throughout the layer.
For $x\geq b$ the lower bound is zero. The force law determines
which potential rises are accessible.

\section{Constant gravitational acceleration}
\label{sec:constant-g}

In a plane-parallel region near a planetary surface, take
$\Psi(h)=gh$, where $h$ is measured upward from the reference level
and $g>0$ is constant. The base pressure scale height is
$H_*=RT_0/g$.
With $x=h/H_*$, \cref{eq:general-pressure}
then gives
\begin{equation}
 \frac{P(h)}{P_0}=\left(1-\frac{h}{h_0}\right)^b,\qquad
 \frac{n(h)}{n_0}=\left(1-\frac{h}{h_0}\right)^{b-1},\qquad
 \frac{T(h)}{T_0}=1-\frac{h}{h_0},
 \label{eq:P-constant-g}
\end{equation}
where $h_0=w_0/g=bH_*$. Pressure, density and temperature all reach
zero at $h_0$. The power law represents gas only up to that level.
The dry adiabatic lapse rate and the height
of the vacuum surface are consequently related by
\begin{equation}
 \Gamma_d\equiv-\frac{\dd T}{\dd h}=\frac{g}{c_p}
     =\frac{\gamma-1}{\gamma}\frac{mg}{\kb},
 \qquad h_0=\frac{T_0}{\Gamma_d}.
 \label{eq:dry-lapse-molecular}
\end{equation}
For diatomic molecules with rotational degrees of freedom excited
and vibrations frozen, equipartition gives $c_v=5R/2$ and
$\gamma=7/5$. The corresponding monatomic value is $5/3$.
For the terrestrial examples we use $R_{\rm d}=287.05\,\mathrm{J\,kg^{-1}\,K^{-1}}$,
$g_0=9.80665\,\mathrm{m\,s^{-2}}$ and $\gamma=7/5$, so
$c_{pd}=\gamma R_{\rm d}/(\gamma-1)=1004.675\,\mathrm{J\,kg^{-1}\,K^{-1}}$.
At $T_0=288.15\,\mathrm K$ these values give
$\Gamma_d=9.761\,\mathrm{K\,km^{-1}}$, $H_*=8.434\,\mathrm{km}$ and
$h_0=29.52\,\mathrm{km}$. The last value is the vacuum height obtained
by extending the same dry isentrope throughout the column.

\subsection{Column number density and the finite upper boundary}

Integrating the force balance from the base to the top gives the
column number density $N_{\rm col}=\int n(h)\,\dd h$ without specifying the
temperature profile,
\begin{equation}
  mgN_{\rm col}=P_0-P_{\rm top}.
  \label{eq:finite-column}
\end{equation}
The plane-parallel isentrope has finite support because its base
enthalpy is finite. The isotherm has an exponential tail. At matched
$P_0$ and zero top pressure both columns have $N_{\rm col}=P_0/(mg)$,
so their common mass per unit area is $P_0/g$. Matching $T_0$ as well
gives a common $n_0$ and $H_*$ for comparing the shapes. More generally,
the fraction below height $h$ is $F(h)=[P_0-P(h)]/(P_0-P_{\rm top})$
between the prescribed pressure boundaries.

For $\phi=gh$, a lapse rate $0\leq-\dd T/\dd h\leq\Gamma_d$
is sufficient for both conditions in \cref{eq:pressure-bounds}.
For zero top pressure $P(h)/P_0$ is also the mass fraction above $h$,
so the same inequality bounds the cumulative mass distribution.

\begin{figure}[!htbp]
  \centering
  \includegraphics[width=\linewidth]{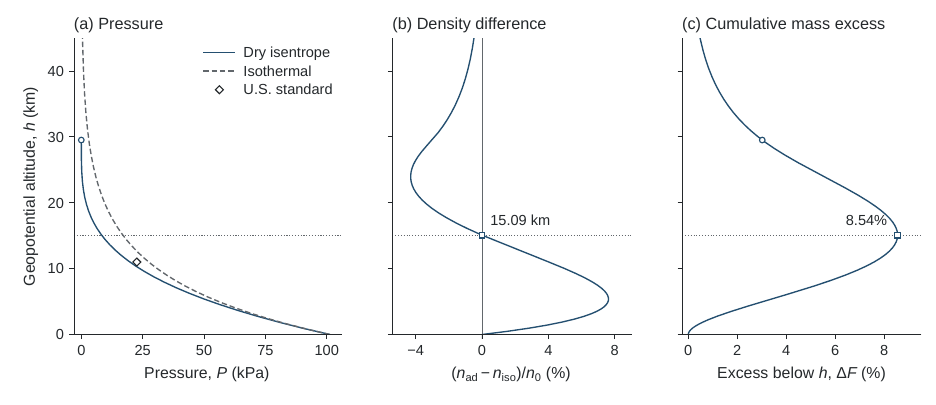}
  \caption{Pressure and mass distribution in dry, plane-parallel columns with
$P_0=101.325\,\mathrm{kPa}$, $T_0=288.15\,\mathrm K$,
$\gamma=7/5$ and $H_*=8.434\,\mathrm{km}$. Altitude increases upward on a shared scale.
(a) The diamond gives the U.S. Standard Atmosphere pressure of
$22.632\,\mathrm{kPa}$ at $11\,\mathrm{km}$ geopotential altitude~\cite{isa1976}.
(b) The dry isentrope has an excess number density below $h_{\rm c}=15.09\,\mathrm{km}$
and a deficit above it. (c) Integrating this difference gives the excess
mass below each altitude, expressed as a fraction $\Delta F=(P_{\rm iso}-P_{\rm ad})/P_0$
of the common column mass. It peaks at $8.54\%$ at the density crossing
(squares and horizontal dotted line). Open circles mark the isentropic
top at $h_0=29.52\,\mathrm{km}$.}
  \label{fig:columns}
\end{figure}

The width of \cref{eq:pressure-bounds},
$\Delta F(x)=\e^{-x}-[1-x/b]_+^b$, is also the difference
$F_{\rm poly}-F_{\rm iso}$ in the two limiting columns. Its derivative
for $0<x<b$ is the difference of their number densities in units of $n_0$.
Thus the maximum separation occurs at the unique interior density crossing
$x_{\rm c}$,
\begin{equation}
 (b-1)\ln(1-x_{\rm c}/b)+x_{\rm c}=0,\qquad 1<x_{\rm c}<b.
 \label{eq:column-crossing}
\end{equation}
The left-hand side vanishes at zero, rises to a maximum at $x=1$,
and decreases to $-\infty$ as $x\to b$. Beyond $b$, $\Delta F$ decreases
exponentially. At the crossing the densities are equal, so the pressure
ratio is simply the temperature ratio,
$P_{\rm ad}/P_{\rm iso}=1-x_{\rm c}/b$. The maximum gap is therefore
$\Delta F(x_{\rm c})=(x_{\rm c}/b)\exp(-x_{\rm c})$. For $\gamma=7/5$, $x_{\rm c}=1.789$, so the crossing lies at
$15.09\,\mathrm{km}$ for the stated base temperature. Below the crossing
the dry isentrope holds an extra $8.54\%$ of the total column mass,
exactly balancing its deficit above it (\cref{fig:columns}).

A second measure of redistribution is the mean particle height.
For either zero-top-pressure column define
$\langle h\rangle=N_{\rm col}^{-1}\int h\,n(h)\,\dd h$.
Substitution of $mn=-g^{-1}\dd P/\dd h$ and integration by parts
remove the boundary term $hP$ and give
$\langle h\rangle=P_0^{-1}\int P(h)\,\dd h$. Evaluating the
polytropic and exponential integrals then yields
\begin{equation}
 \langle h\rangle_{\rm poly}=\frac{\gamma}{2\gamma-1}H_*,
 \qquad \langle h\rangle_{\rm iso}=H_* .
 \label{eq:column-mean-height}
\end{equation}
For $\gamma=7/5$ the mean height is $7H_*/9$ on the isentrope,
about 22\% below the isothermal value.

\section{Spherically symmetric prescribed gravitational field}
\label{sec:spherical}

Consider a test atmosphere outside a spherical body of mass $M$ and
radius $R_0$. If the atmosphere's self-gravity is negligible, the
gravitational potential per unit mass is $\Psi(r)=-GM/r$. It rises
outward by
\begin{equation}
  \Psi(r)-\Psi(R_0)=\frac{GM}{R_0}\left(1-\frac{R_0}{r}\right).
  \label{eq:spherical-delta}
\end{equation}
In contrast to constant gravity, the available rise is finite.
Set $u=r/R_0$ and compare the base enthalpy with this rise through
\begin{equation}
  \chi=\frac{w_0}{GM/R_0},\qquad
  \alpha=\frac{1}{\chi}=\frac{\gamma-1}{\gamma}
                 \frac{mGM}{\kb T_0R_0}.
  \label{eq:alpha-spherical}
\end{equation}
For this field, \cref{eq:general-pressure} gives
\begin{equation}
  \frac{T}{T_0}=1-\alpha(1-u^{-1}),\qquad
  \frac{\rho}{\rho_0}=\left(\frac{T}{T_0}\right)^{n_{\!p}},\qquad
  \frac{P}{P_0}=\left(\frac{T}{T_0}\right)^{n_{\!p}+1},
  \quad n_{\!p}=\frac{1}{\gamma-1}.
  \label{eq:spherical-pressure}
\end{equation}
Here $n_{\!p}$ denotes the polytropic index, while $n$ denotes
particle number density. The potential increases outward, so all
three profiles decrease along the outward radial branch. For $0<\chi<1$
($\alpha>1$), the enthalpy vanishes at the finite radius
\begin{equation}
  \frac{r_{\rm out}}{R_0}=\frac{1}{1-\chi}
       =\frac{\alpha}{\alpha-1},\qquad
  \left.\frac{\partial\ln r_{\rm out}}{\partial\ln w_0}\right|_{M,R_0}
       =\frac{\chi}{1-\chi}.
  \label{eq:rout}
\end{equation}
The geometric depth of this atmosphere is
$r_{\rm out}-R_0=R_0\chi/(1-\chi)$. A constant-gravity extrapolation
from the base gives $w_0/g(R_0)=R_0\chi$. The ratio of spherical to
plane-parallel depth is $1/(1-\chi)$, which tends to unity for a thin
atmosphere and grows without bound as $\chi\to1^-$.

There is also a finite range of potential over which to compare the
isentrope and the isotherm. Here $x=(b/\chi)(1-u^{-1})$, so the
largest accessible $x$ is approached at infinity, $x_\infty=b/\chi$.
If $x_{\rm c}<x_\infty$, the maximum pressure separation from
\cref{eq:column-crossing} occurs at
$r_{\rm c}=R_0/(1-x_{\rm c}/x_\infty)$. Otherwise the separation
grows at every finite radius and approaches its supremum at
infinity. A prescribed exterior boundary can truncate either profile
at a smaller radius.

The radius sensitivity in \cref{eq:rout} diverges as $w_0$ approaches
$GM/R_0$ from below.
At $\chi=1$, the density instead falls as $\rho_0 u^{-n_{\!p}}$ and
reaches zero only at infinity. Its volume integral converges precisely
when $n_{\!p}>3$, or $1<\gamma<4/3$. For $\chi>1$, the density tends to a positive constant. The isothermal
solution also illustrates the effect of a finite potential rise,
\begin{equation}
 \frac{P_{\rm iso}(r)}{P_0}
 =\exp\left[-\frac{GM}{RT_0}\!
           \left(\frac{1}{R_0}-\frac{1}{r}\right)\right].
 \label{eq:spherical-isothermal}
\end{equation}
Its limiting pressure at infinity is $P_0\exp[-GM/(RT_0R_0)]>0$.
The associated positive limiting density gives infinite gas mass.
The same outer-pressure difficulty arose in Parker's analysis of a
static, thermally conducting solar corona, whose asymptotic pressure
exceeded what the interstellar medium could supply \cite{parker1958}.
The hydrostatic profile requires an outer pressure match. Determining
whether an expanding solution develops requires a dynamical model.

\subsection{Prescribed external field versus self-gravity}

The size of a finite atmosphere affects the consistency of the
prescribed-field approximation. For the spherical profiles, the ratio of the gas
field to the core field at radius $r$ equals $M_{\rm gas}(<r)/M$.
On the finite branch set $\delta=1-\chi=R_0/r_{\rm out}$. Changing
variables to $t=r/r_{\rm out}$ in $4\pi\int\rho r^2\dd r$ gives
\begin{equation}
  \frac{M_{\rm gas}}{4\pi\rho_0R_0^3}
  =\frac{\delta^{\,n_{\!p}-3}}{(1-\delta)^{n_{\!p}}}
       \int_{\delta}^1 t^{2-n_{\!p}}(1-t)^{n_{\!p}}\,\dd t.
  \label{eq:spherical-mass}
\end{equation}
At fixed $M,R_0,\rho_0$ the normalized mass grows as
$\delta^{\,n_{\!p}-3}$ for $n_{\!p}<3$ and as $\ln(1/\delta)$
for $n_{\!p}=3$. It tends to $1/(n_{\!p}-3)$ for $n_{\!p}>3$.
For example, at $\gamma=7/5$ the limiting integral is
$\int_0^1t^{-1/2}(1-t)^{5/2}\,\dd t=5\pi/16$.
The normalized mass is therefore asymptotic to $(5\pi/16)\delta^{-1/2}$.
At any fixed positive base density, the assumption $M_{\rm gas}\ll M$
then fails before the formal infinite-radius limit.

When the gas supplies an appreciable fraction of the gravitational field,
the enclosed mass $M+M_{\rm gas}(<r)$ enters the force law. The
density and potential must then be determined together from the
polytropic law, Poisson's equation and the base conditions at $R_0$.
Emden treated gas envelopes surrounding a rigid core
\citep[Chap.~XIII, p.~195]{emden1907}. A gas sphere extending to a regular
centre has a different inner boundary condition and gives the classical
Lane--Emden problem \cite{lane1870,emden1907,chandrasekhar}.

\section{Uniform rotation}
\label{sec:rotation}

Consider a fluid rotating uniformly with angular velocity
$\bm\Omega=\Omega\bm e_z$. In the rotating frame the fluid is at
rest and the Coriolis acceleration vanishes. Let $s=r\sin\theta$ be
the cylindrical radius and $\theta$ the colatitude. Since
$\bm e_s=\sin\theta\,\bm e_r+\cos\theta\,\bm e_\theta$, the
centrifugal acceleration and its potential are
\begin{equation}
 \bm a_{\cf}=\Omega^2s\bm e_s
  =\Omega^2r(\sin^2\theta\,\bm e_r+
       \sin\theta\cos\theta\,\bm e_\theta),\qquad
 \Psi_{\cf}=-\tfrac12\Omega^2s^2.
 \label{eq:centrifugal-spherical}
\end{equation}
The negative sign ensures $-\grad\Psi_{\cf}$ points away from the
axis. The effective potential and the two nonzero components of
hydrostatic balance are
\begin{align}
 \Psi_{\eff}&=\Phi_{\gr}-\tfrac12\Omega^2r^2\sin^2\theta ,
 \label{eq:effective-potential}\\
 \partial_r P&=-\rho\,\partial_r\Psi_{\eff},\qquad
 \frac1r\partial_\theta P=-\frac{\rho}{r}\partial_\theta\Psi_{\eff}.
 \label{eq:rotating-components}
\end{align}
In a spherical gravitational field the centrifugal force reduces
the inward radial acceleration most strongly on the equator.
The polar component also generates a pressure gradient along a
sphere. Both enter the location of a free surface.

For a globally isentropic polytrope the first integral gives
\begin{equation}
  \frac{P(r,\theta)}{P_0}=
    \left[1-\frac{\Psi_{\eff}(r,\theta)-\Psi_{\eff,0}}{w_0}
    \right]^{\gamma/(\gamma-1)}
  \label{eq:rotating-pressure}
\end{equation}
within the connected gas region containing the reference point.

Retain the point-mass field of \cref{sec:spherical} and choose the
equatorial base $(R_0,\pi/2)$. Let $\eta=\Omega^2R_0^3/(GM)$.
For $0<\eta<1$, effective gravity at the equatorial base points inward.
With $u=r/R_0$, denote the equatorial potential rise in units of
$GM/R_0$ by $D(u)$. The rise at any colatitude is
\begin{equation}
  \frac{\Psi_{\eff}(r,\theta)-\Psi_{\eff,0}}{GM/R_0}
       =D(u)+\frac{\eta}{2}u^2\cos^2\theta,\qquad
  D(u)=1-\frac1u-\frac{\eta}{2}(u^2-1).
  \label{eq:rotating-equatorial-rise}
\end{equation}
The equator minimizes the effective potential on every sphere.
Since $D'(u)=u^{-2}-\eta u$ and
$D''(u)=-2u^{-3}-\eta<0$, the equatorial rise reaches a unique
maximum. The critical ring and the corresponding enthalpy threshold are
\begin{equation}
  u_{\rm c}=\eta^{-1/3},\qquad
  \chi_{\rm crit}(\eta)=D(u_{\rm c})
       =1-\tfrac32\eta^{1/3}+\tfrac12\eta .
  \label{eq:rotating-barrier}
\end{equation}
Every continuous path from the base to infinity crosses
$u=u_{\rm c}$, where the potential rise is at least $\chi_{\rm crit}$
in these units. The equatorial path attains this bound and thus gives the lowest
potential barrier on any route to infinity.

If $0<\chi<\chi_{\rm crit}$, the smaller root of $D(u)=\chi$ is the
equatorial edge of the atmosphere. The positive-enthalpy region
beyond the larger root is disconnected from the base. At
$\chi=\chi_{\rm crit}$ the two roots coincide at the critical ring of
the Roche equipotential~\cite{roche}. The pressure
vanishes there, and the inner positive-pressure region is still
bounded. For $\chi>\chi_{\rm crit}$ positive pressure extends along
the equator to arbitrarily large radius. This is the loss of a
vacuum-bounded equilibrium. An outflow rate would require dynamics.

Closure is set by the outer potential barrier. Coverage also
depends on the shape of the solid base. Consider a smooth, star-shaped
base $B$ with equatorial radius $R_0$ and $r_B(\theta)\le R_0$.
Effective potential increases radially for $r< R_0u_{\rm c}$ at
every latitude. On the inner branch the gas therefore covers the
whole base at positive pressure, with a smooth free surface, precisely when
\begin{equation}
  \max_{B}\frac{\Psi_{\eff}-\Psi_{\eff,0}}{GM/R_0}
  <\chi<\chi_{\rm crit}(\eta).
  \label{eq:base-confinement}
\end{equation}
The lower inequality requires positive enthalpy everywhere on $B$.
The upper inequality keeps the free surface inside the critical ring.

\begin{figure}[!htbp]
  \centering
  \includegraphics[width=\linewidth]{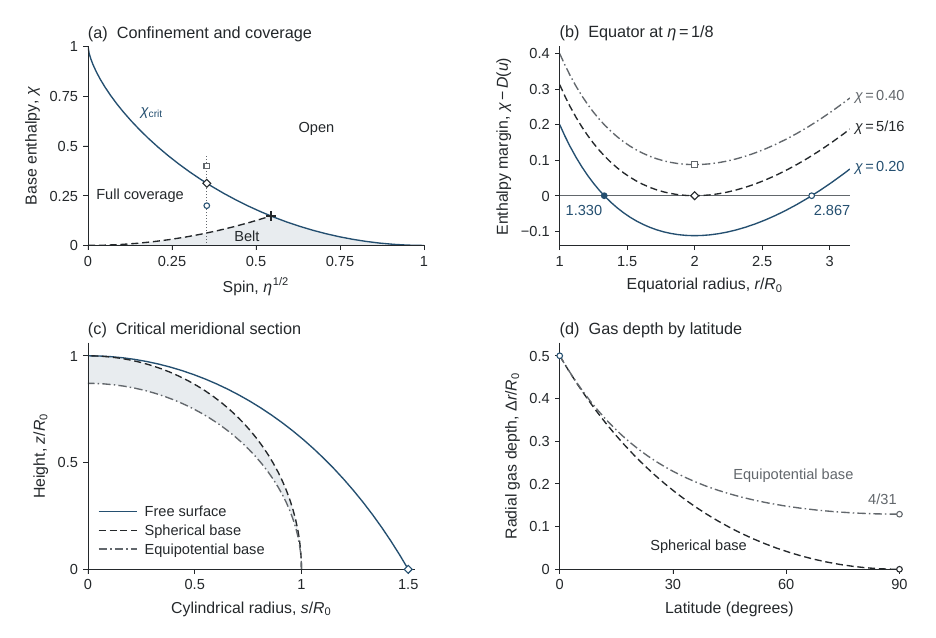}
  \caption{Rotational confinement and coverage in a point-mass field.
(a) The axes are spin $\sqrt{\eta}=\Omega/(GM/R_0^3)^{1/2}$ and base enthalpy
$\chi=w_0/(GM/R_0)$. Below the confinement threshold $\chi_{\rm crit}$,
the dashed line $\chi=\eta/2$ separates full coverage of a spherical base
from an equatorial belt (shaded).
(b) At $\eta=1/8$ and $\chi=0.20$, the inner root at $r/R_0=1.330$ bounds the
base-connected gas. The open circle at $2.867$ marks a disconnected branch.
At $\chi=5/16$ the margin touches zero at $r/R_0=2$.
(c) Meridional quadrant at the $+$ in (a), with equal axis scales.
Both models share the same free surface. The shaded band between the bases
contains gas only for the equipotential base. (d) The radial depth $\Delta r$ at each latitude is the
difference between the free-surface and base radii. Both depths are $R_0/2$
at the equator. At the pole they are zero for the spherical base and
$4R_0/31$ for the equipotential base.}
  \label{fig:confinement}
\end{figure}

\Cref{fig:confinement} illustrates this interval for two choices of solid base.

On a spherical base, the potential rise from the equator is
$(\eta/2)\cos^2\theta$ in units of $GM/R_0$, with the largest rise
at the poles. Positive pressure at the poles therefore requires
$\chi>\eta/2$. The full condition in \cref{eq:base-confinement} becomes
\begin{equation}
  \eta/2<\chi<\chi_{\rm crit}(\eta).
  \label{eq:polar-coverage}
\end{equation}
This interval exists only for $\eta<8/27$. At $\eta=8/27$ and
$\chi=4/27$ the critical surface touches the poles of the base
and reaches $3R_0/2$ at the equator, the classical critical
Roche radius ratio~\citep[Sec.~43.2, p.~561]{roche}.

For comparison, choose the inner closed equipotential through
$(R_0,\pi/2)$ as the solid base. The gravitational monopole, rotation rate, equatorial radius
and equatorial gas state are the same in both cases. Its polar radius is
$R_{\rm p}=R_0/(1+\eta/2)$. The potential is constant over this
base, so $w=w_0$ and $P=P_0$ everywhere on it. Full coverage and
smooth confinement now require only $0<\chi<\chi_{\rm crit}$.
At $\eta=8/27$ and $\chi=2/27$, for example, the spherical base
carries gas only within $45^\circ$ of the equator, whereas the
equipotential base is covered at every latitude. For the same
equatorial state both bases select the same level for the free
surface (\cref{fig:confinement}).

\subsection{Restriction on differential rotation}

Uniform rotation is not the only rotation law compatible with a
centrifugal potential. For steady, purely azimuthal axisymmetric
motion with angular velocity $\Omega(s,z)$, the azimuthal component
of $\grad\times(s\Omega^2\bm e_s)$ is $\partial_z(s\Omega^2)$.
A barotropic equilibrium in a conservative gravitational field
requires this curl to vanish. Thus the angular velocity is constant
on cylinders, the Poincar\'e--Wavre theorem \cite{poincare1893,wavre1932}.
For $\Omega=\Omega(s)$ the effective-potential construction applies with
\begin{equation}
  \Psi_{\cf}(s)=-\int_0^s\Omega^2(s')s'\,\dd s'.
  \label{eq:differential-rotation-potential}
\end{equation}
For a general rotation law the curl of steady force balance instead gives
\begin{equation}
 s\,\partial_z\Omega^2
  =\frac{(\grad P\times\grad\rho)_\varphi}{\rho^2}.
 \label{eq:thermal-wind}
\end{equation}
Thus vertical shear requires a baroclinic pressure--density
distribution under the stated force assumptions. An imposed
$\Omega(s,z)$ with axial shear cannot be represented by a scalar
centrifugal potential. Meridional circulation, magnetic stresses, or
other forces would require their own terms in the momentum balance.

\section{Adiabatic lapse rates}
\label{sec:lapse}

\subsection{Dry adiabatic lapse rate}

The barometric bounds in \cref{eq:pressure-bounds} involve the
temperature gradient of the environment. A displaced parcel samples
the same pressure field, but its temperature follows from its own
energy balance. For a reversible adiabatic displacement of dry air,
the first law and $pv=R_dT$ give
\begin{equation}
 c_{pd}\dd T=v\,\dd p,\qquad
 T=T_b(p/p_b)^{R_d/c_{pd}},
 \label{eq:dry-pressure-adiabat}
\end{equation}
where $v=1/\rho_{\rm parcel}$ and the specific heat $c_{pd}$ is constant.
If the parcel maintains pressure equilibrium with a hydrostatic
environment, $\dd p/\dd h=-\rho_{\rm env}g$ and hence \cite{peters}
\begin{equation}
 -\frac{\dd T_{\rm parcel}}{\dd h}
   =\rho_{\rm env}g\left(\frac{\dd T}{\dd p}\right)_{\!s}
   =\frac{g}{c_{pd}}\frac{\rho_{\rm env}}{\rho_{\rm parcel}} .
 \label{eq:dry-parcel-general}
\end{equation}
At equal parcel and environmental densities this gives the familiar
$\Gamma_d=g/c_{pd}$. Equality holds throughout a reference column on
the parcel's dry adiabat. In a stratified environment an initially
density-matched parcel can acquire buoyancy as it rises.

\subsection{Moist saturated lapse rate}
\label{subsec:moist_adiabatic_lapse_rate}

A rising saturated parcel cools by expansion and releases latent heat
as water vapor condenses. In the standard pseudo-adiabatic construction
newly formed condensate leaves immediately at parcel temperature
\cite{emanuel1994,moist}. The mass of dry air is conserved, while
water and its enthalpy leave the parcel. A reversible moist adiabat
retains the condensate and its heat capacity \cite{li2018}. We assume
ideal gases, saturation over liquid water, and constant specific heat
capacities. We neglect entrainment, ice, liquid specific volume, and
the drag and kinetic energy of precipitation.

\begin{figure}[!htbp]
 \centering
 \includegraphics[width=\linewidth]{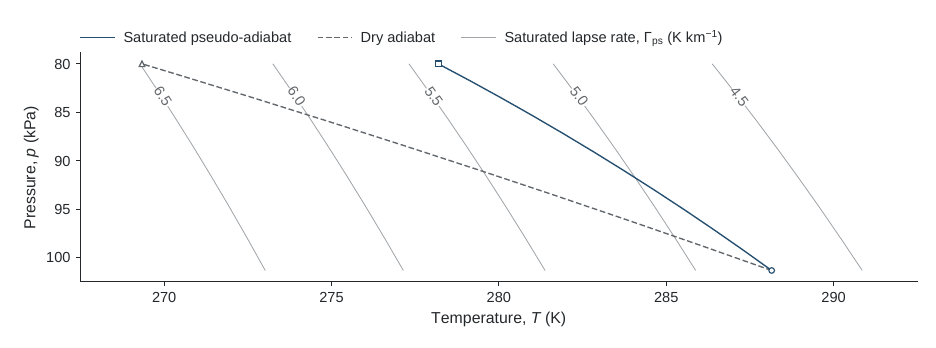}
 \caption{Dry (dashed) and saturated (solid) parcel ascent from
$288.15\,\mathrm K$ and $101.325\,\mathrm{kPa}$ (circle).
At $80\,\mathrm{kPa}$ the saturated parcel (square) is $8.85\,\mathrm K$
warmer than the dry parcel (triangle). Thin contours give the local
pseudo-adiabatic lapse rate $\Gamma_{ps}(T,p)$ for a saturated parcel
with immediate condensate removal and equal parcel and ambient densities.
Along the saturated path this rate rises from $4.76$ to
$5.40\,\mathrm{K\,km^{-1}}$.}
 \label{fig:lapse}
\end{figure}

Let $r_s$ be the mass of saturated vapor per unit dry-air mass and
$e_s(T)$ its partial pressure. At total pressure $p>e_s$ the volume
$v_d$ per unit dry-air mass and the parcel density satisfy
\begin{equation}
 r_s=\frac{R_d}{R_v}\frac{e_s}{p-e_s},\qquad
 v_d=\frac{(R_d+r_sR_v)T}{p},\qquad
 \rho_{\rm parcel}=\frac{1+r_s}{v_d},
 \label{eq:moist_saturation_mixing_ratio}
\end{equation}
where $R_v$ is the gas constant of water vapor. Denote the specific
enthalpies of dry air, water vapor and liquid water by $w_d,w_v,w_\ell$.
The remaining gas has enthalpy $w_d+r_s w_v$ per unit dry-air mass.
During ascent $\dd r_s<0$, so the departing mass carries enthalpy
$-w_\ell\dd r_s$. The open-system balance
$\dd(w_d+r_sw_v)=v_d\,\dd p+w_\ell\,\dd r_s$ then gives
\begin{equation}
 (c_{pd}+r_s c_{pv})\,\dd T+L_v\,\dd r_s=v_d\,\dd p,\qquad
 L_v=w_v-w_\ell=L_{\rm r}+\Delta c\,(T-T_{\rm r}),
 \quad \Delta c=c_{pv}-c_l .
 \label{eq:moist_first_law}
\end{equation}
Here $L_{\rm r}$ is the latent heat at the reference temperature $T_{\rm r}$.
With $e_{\rm r}=e_s(T_{\rm r})$, integration of the Clausius--Clapeyron
relation $\dd\ln e_s/\dd T=L_v/(R_vT^2)$ yields
\begin{equation}
 e_s=e_{\rm r}\left(\frac{T}{T_{\rm r}}\right)^{\Delta c/R_v}
 \exp\!\left[
 \frac{L_{\rm r}-\Delta c\,T_{\rm r}}{R_v}
 \left(\frac1{T_{\rm r}}-\frac1T\right)\right].
 \label{eq:saturation_vapor_pressure}
\end{equation}
Both $e_s$ and the dry-air partial pressure $p-e_s$ vary during ascent.
Writing $\mu=p/(p-e_s)$, differentiating the mixing ratio gives
$\dd r_s=-r_s\,\dd p/(p-e_s)+\mu L_vr_s\,\dd T/(R_vT^2)$.
Substituting in \cref{eq:moist_first_law} determines the slope
of the pseudo-adiabat and its conversion to a local cooling rate,
\begin{align}
 \left(\frac{\dd T}{\dd p}\right)_{\!ps}
  &=\frac{v_d+L_vr_s/(p-e_s)}
  {c_{pd}+r_s c_{pv}+\mu L_v^2r_s/(R_vT^2)},
 \label{eq:intermediate_moist_lapse}\\
 \Gamma_{ps}&=\frac{\rho_{\rm env}}{\rho_{\rm parcel}}
 \frac{(1+r_s)g}{v_d}\left(\frac{\dd T}{\dd p}\right)_{\!ps}.
 \label{eq:moist_pseudoadiabatic_lapse_rate}
\end{align}
In the dry limit $r_s\to0$ these expressions recover
\cref{eq:dry-parcel-general}.

For the numerical example in \cref{fig:lapse} we use
$R_d=287.05\,\mathrm{J\,kg^{-1}\,K^{-1}}$,
$c_{pd}=(7/2)R_d$, and $g_0=9.80665\,\mathrm{m\,s^{-2}}$.
For water we take $(R_v,c_{pv},c_l)=(461.5,1850,4186)$ in
$\mathrm{J\,kg^{-1}\,K^{-1}}$, with $e_{\rm r}=611\,\mathrm{Pa}$ and
$L_{\rm r}=2.50\times10^6\,\mathrm{J\,kg^{-1}}$ at $T_{\rm r}=273.15\,\mathrm K$.
At $288.15\,\mathrm K$ and $101.325\,\mathrm{kPa}$ these values give
$e_s=1.7034\,\mathrm{kPa}$ and $r_s=0.010635$. The latent term in the
denominator of \cref{eq:intermediate_moist_lapse} contributes
$1715\,\mathrm{J\,kg^{-1}\,K^{-1}}$ per unit dry-air mass, compared with
$1024\,\mathrm{J\,kg^{-1}\,K^{-1}}$ from the retained gas. Integration
to $80\,\mathrm{kPa}$ gives $278.19\,\mathrm K$ for the saturated parcel
and $269.34\,\mathrm K$ on the dry adiabat. The saturated parcel has
lost $3.762\,\mathrm g$ of water per kilogram of dry air. Its latent
term has fallen to $1205\,\mathrm{J\,kg^{-1}\,K^{-1}}$, and its
density-matched cooling rate has risen from $4.7643$ to
$5.3954\,\mathrm{K\,km^{-1}}$.

\section{Relativistic equation of state and the RRG model}
\label{sec:rrg}

\subsection{Static balance and relativistic enthalpy}

A gas may have negligible bulk velocity while its individual particles
are relativistic. In this regime internal energy and pressure contribute
to the response to gravity. Let $n$ be the proper number density of a
single conserved particle species of rest mass $m$, $\mathcal E$ the
total energy density including rest energy, and $P$ the isotropic
pressure. We prescribe the external field and neglect the gravity of
the gas. In a static spacetime the lapse $A(\bm x)>0$ relates proper
time to coordinate time through $\dd\tau=A\,\dd t$ for an observer at
rest. Projection of the perfect-fluid conservation law onto a spatial
direction gives \cite{gourgoulhon,shapirorelativity}
\begin{equation}
  \dd P=-(\mathcal E+P)\,\dd\ln A,\qquad
  \grad P\simeq-\frac{\mathcal E+P}{c^2}\grad\Phi
  \quad (A\simeq 1+\Phi/c^2).
  \label{eq:weak-field-rel-hydro}
\end{equation}
The first relation is exact. The second assumes a weak field and makes
no expansion in particle speed.

For a gas of uniform entropy per particle, the first law gives
$\dd\mathcal E=(\mathcal E+P)\dd n/n$. Let
$w_{\rm rel}=(\mathcal E+P)/(mn)$ be the enthalpy per unit rest mass,
including rest energy. The enthalpy per particle is $m w_{\rm rel}$.
Differentiation along the isentrope gives $mn\,\dd w_{\rm rel}=\dd P$,
so
\begin{equation}
 \frac{\dd P}{\mathcal E+P}=\dd\ln w_{\rm rel}=-\dd\ln A,\qquad
 w_{\rm rel}A=w_{{\rm rel},0}A_0 .
 \label{eq:rrg-hydrostatic-profile}
\end{equation}
This is the static isentropic form of the relativistic Bernoulli
integral \cite{gourgoulhon}. In the cold, weak-field limit,
$w_{\rm rel}\simeq c^2+w$ recovers $w+\Phi=\mathrm{constant}$,
where $w$ is the Newtonian specific enthalpy. Global thermal
equilibrium under heat exchange between levels instead imposes the
Tolman--Ehrenfest temperature condition $TA=\mathrm{constant}$
\cite{tolmanehrenfest}.

\subsection{The Reduced Relativistic Gas equation of state}

In the Reduced Relativistic Gas (RRG) model all particles have a
common momentum magnitude $p_\star$, with isotropically distributed
directions in the fluid rest frame \cite{rrg}. The energy and speed of
one particle obey $\varepsilon^2=m^2c^4+p_\star^2c^2$ and
$v=p_\star c^2/\varepsilon$. Averaging the normal momentum flux over
directions gives
\begin{equation}
 \mathcal E=n\varepsilon,\qquad
 P=\frac{np_\star v}{3}
  =\frac{n}{3}\frac{\varepsilon^2-m^2c^4}{\varepsilon},\qquad
 \frac{P}{\mathcal E}=\frac13\left(1-\frac{m^2c^4}{\varepsilon^2}\right).
 \label{eq:rrg-eos}
\end{equation}
Sakharov used this interpolation between cold matter and radiation-like
pressure in a cosmological equation of state \citep[Eq.~(16)]{sakharov}.
Its mechanical relation is also known as the Taub--Mathews equation of
state. Mignone and McKinney compared this closure with a constant-index
gas in relativistic shock and accretion calculations \cite{mignone}.
Here a hydrostatic layer isolates its effect on pressure support.
On an isentrope the first law can be written
$\dd\varepsilon=P\,\dd n/n^2$. Inserting \cref{eq:rrg-eos} yields
\begin{equation}
 \frac{\dd(\varepsilon^2-m^2c^4)}{\varepsilon^2-m^2c^4}
       =\frac23\frac{\dd n}{n},\qquad
 \varepsilon(n)=\sqrt{m^2c^4+C n^{2/3}},\qquad
 P(n)=\frac{C n^{5/3}}{3\varepsilon(n)} .
 \label{eq:rrg-epsilon-n}
\end{equation}
The positive constant $C$ is fixed by the base state. Write
$\zeta=\varepsilon/(mc^2)$ and $q=1-\zeta^{-2}=v^2/c^2$.
The pressure exponent and its variation along the isentrope are
\begin{equation}
 \Gamma_1=\frac{\dd\ln P}{\dd\ln n}=\frac53-\frac{q}{3},\qquad
 \frac{\dd\Gamma_1}{\dd\ln n}=-\frac{2}{9}q(1-q).
 \label{eq:rrg-gamma}
\end{equation}
Increasing density drives $\Gamma_1$ from $5/3$ toward $4/3$.
To quantify the cost of freezing it at the base, put $\xi=n/n_0$,
$q_0=1-\zeta_0^{-2}$, and $P_{\rm f}=P_0\xi^{\Gamma_{1,0}}$.
Then
\begin{equation}
 \frac{P_{\rm f}}{P_{\rm RRG}}
   =\xi^{-q_0/3}\sqrt{1-q_0+q_0\xi^{2/3}},\qquad
 0\leq\ln\frac{P_{\rm f}}{P_{\rm RRG}}\leq\frac{(\ln\xi)^2}{36}.
 \label{eq:rrg-error}
\end{equation}
Indeed, the pressures and slopes coincide at $n_0$, and the curvature
in \cref{eq:rrg-gamma} lies between $-1/18$ and zero. Integrating
twice gives the bound on either side of the base. A density change
by a factor of up to $3.76$ in either direction guarantees a pressure
error below $5\%$ for any initial particle speed.

The same equation of state gives the barometric profile in closed form.
Measure the lapse rise by $y=\ln(A/A_0)$ and write
$\hat w=w_{\rm rel}/c^2=(4\zeta^2-1)/(3\zeta)$.
At the chosen level \cref{eq:rrg-hydrostatic-profile} gives
$\hat w=\hat w_0\e^{-y}$. The positive root of
$4\zeta^2-3\hat w\zeta-1=0$ then yields
\begin{equation}
 \zeta(y)=\frac{3\hat w+\sqrt{9\hat w^2+16}}8,\qquad
 \frac{n}{n_0}=\left(\frac{\zeta^2-1}{\zeta_0^2-1}\right)^{3/2},\qquad
 \frac{P}{P_0}=\frac{n}{n_0}
           \frac{\zeta-\zeta^{-1}}{\zeta_0-\zeta_0^{-1}} .
 \label{eq:rrg-profile-explicit}
\end{equation}
As $n\to0$, $w_{\rm rel}\to c^2$. The gas reaches a vacuum surface
if the field attains $y=\ln\hat w_0$, the relativistic counterpart of
the finite enthalpy condition in \cref{sec:general}.
Where $\mathcal E\simeq3P$ throughout a layer,
\cref{eq:weak-field-rel-hydro} gives $P/P_0\simeq\e^{-4y}$.
At intermediate energies \cref{eq:rrg-profile-explicit} retains both
rest and internal energy.

\subsection{Pressure at fixed density and at fixed gravitational lapse}

The reduced gas represents the momentum distribution by one energy.
A thermal gas has a distribution of momenta at each local temperature
\cite{juttner,synge1957}. To compare them, set
$\vartheta=P/(nmc^2)=\kb T/(mc^2)$, using $P=n\kb T$ to define the
RRG temperature scale. For the RRG,
differentiating $\vartheta=(\zeta-\zeta^{-1})/3$ gives the heat
capacity per particle $C_V/\kb=3\zeta^2/(\zeta^2+1)$. Its cold and hot
limits are $3/2$ and $3$, respectively. Since
$mw_{\rm rel}=\varepsilon+\kb T$, the heat capacities also satisfy
$C_P-C_V=\kb$ and $C_P/C_V=\Gamma_1$. We compare this gas with the
classical thermal gas of Synge and with an ideal gas whose exponent is
fixed at $\Gamma_{1,0}$. Their dimensionless enthalpies are
\cite{synge1957,mignone}
\begin{equation}
 \hat w_{\rm RRG}=\tfrac12(5\vartheta+\sqrt{9\vartheta^2+4}),\quad
 \hat w_{\rm S}=\frac{K_3(1/\vartheta)}{K_2(1/\vartheta)},\quad
 \hat w_{\rm f}=1+\frac{\Gamma_{1,0}}{\Gamma_{1,0}-1}\vartheta ,
 \label{eq:rel-closures}
\end{equation}
where $K_\nu$ is a modified Bessel function of the second kind. The
three gases share $m$, $P_0$, $n_0$ and the same cold rest energy.
For $\vartheta_0=1/2$, $\zeta_0=2$ and $\Gamma_{1,0}=17/12$.
Their base enthalpies are $2.5000$, $2.5512$ and $2.7000$, respectively.

A physical scale for this comparison comes from the hot plasma in
the active galaxy NGC~4151. Thermal Comptonization fits to its dim
X-ray state give electron temperatures $\kb T_e\simeq180$--$230\,\mathrm{keV}$,
depending on the assumed geometry \cite{lubinski2010}. At
$200\,\mathrm{keV}$, \cref{eq:rel-closures} gives $\hat w=2.1381$
for the reduced gas and $2.1793$ for the thermal gas. At the same
electron temperature the reduced closure thus underestimates the
electron enthalpy, including rest energy, by $1.89\%$. In an
electron--ion corona the ions carry most of the weight, and the electric
field that maintains quasineutrality couples the two species, so an
electron-only barometric law cannot give the pressure profile of NGC~4151.

For the hydrostatic calculation we hold the composition fixed.
The chosen $\vartheta_0=1/2$ corresponds to $\kb T\simeq256\,\mathrm{keV}$
for electrons or $469\,\mathrm{MeV}$ for protons. In a radiating plasma,
pair creation can change the electron and positron abundances. In a hot
proton gas, inelastic collisions can carry energy into pions
\cite{svensson1982,dermer1986}.

Each model follows its own adiabat. For any of the three, the identity
$mn\,\dd w_{\rm rel}=\dd P$ gives
\begin{equation}
 \ln\frac{P}{P_0}=\int_{\vartheta_0}^{\vartheta}
             \frac{\hat w'(t)}{t}\,\dd t,\qquad
 \frac{n}{n_0}=\frac{P}{P_0}\frac{\vartheta_0}{\vartheta}.
 \label{eq:rel-pressure-profile}
\end{equation}
At prescribed density these relations determine $\vartheta$.
At prescribed lapse one first solves
$\hat w(\vartheta)=\hat w_0\e^{-y}$, then evaluates the pressure
integral. To compare the two operations, choose a point on the RRG
profile and evaluate the other gases first at its density and then at
its lapse. The reference RRG pressure is the same in both cases.

\begin{figure}[!tbp]
\centering
\includegraphics[width=\linewidth]{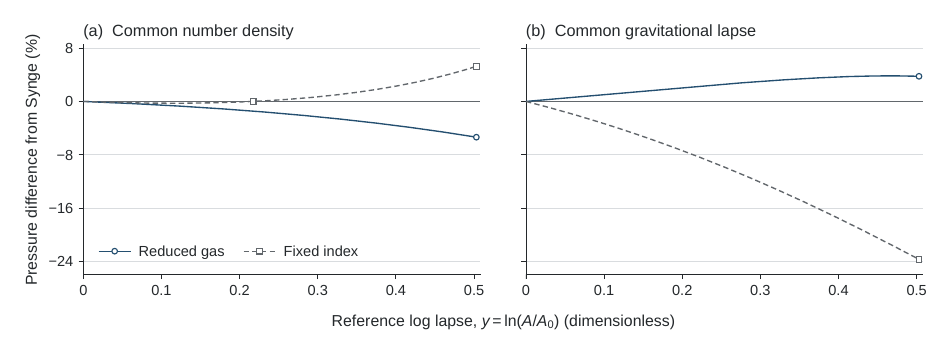}
\caption{Signed pressure differences $100(P_i/P_{\rm S}-1)$ relative to the
thermal gas for the reduced gas (solid, circles) and the fixed-index gas
with $\Gamma_{1,0}=17/12$ (dashed, squares). At each reference lapse rise $y$,
the three isentropes are compared at (a) the same number density
$n_{\rm R}(y)$ or (b) the same gravitational lapse $A_0\exp y$.
At equal density the fixed-index pressure crosses the thermal pressure at
$y=0.2173$, where $n_{\rm R}/n_0=0.4469$. The rightmost markers denote
an eightfold expansion of the reference gas ($y=0.50295$).
\Cref{tab:rel-matching} gives the pressures for this case and for $y=0.02$.}
\label{fig:rrg-profile}
\end{figure}

\begin{table}[!htbp]
\centering
\caption{Normalized pressures on isentropes with common $n_0$, $P_0$ and
$\vartheta_0=1/2$. Each pair of rows refers to one RRG state.
The matching condition fixes either its proper number density $n_{\rm R}$
or its lapse $A$. All entries are dimensionless.}
\label{tab:rel-matching}
\begin{tabular}{@{}cc l rrr@{}}
\toprule
Reference $y$ & $n_{\rm R}/n_0$ & Match & $P_{\rm RRG}/P_0$ &
$P_{\rm S}/P_0$ & $P_{\rm f}/P_0$ \\
\midrule
0.02000 & 0.93160 & Density & 0.904404 & 0.905269 & 0.904499 \\
        &         & Lapse   & 0.904404 & 0.902549 & 0.897049 \\
\addlinespace[2pt]
0.50295 & 0.12500 & Density & 0.047246 & 0.049926 & 0.052556 \\
        &         & Lapse   & 0.047246 & 0.045529 & 0.034737 \\
\bottomrule
\end{tabular}
\end{table}

At $y=0.02$ the RRG pressure is $0.096\%$ below the thermal pressure
at equal density and $0.205\%$ above it at equal lapse. The fixed-index
pressure remains below the thermal value in both comparisons.
After an eightfold RRG expansion, the lapse rise is $0.50295$.
At equal density the fixed-index pressure exceeds the RRG pressure by
$11.2\%$ and the thermal pressure by $5.27\%$. At equal lapse the RRG
has the highest pressure and the fixed-index gas the lowest.
The complete ordering thus reverses at this larger expansion
(\cref{fig:rrg-profile}). The lapse relation is exact. Identifying $y$ with
$(\Phi-\Phi_0)/c^2$ requires a weak field.

\section{Discussion}
\label{sec:discussion}

\paragraph{What can be inferred from two pressure levels?}
The classical profiles follow from the same hydrostatic equation.
Their common base pressure fixes the column weight for a specified top
pressure. Their different equations of state determine how rapidly
that weight accumulates with height. The pressure contrast is small
close to the base. At matched $P_0,T_0$ the two pressures have
the same first derivative, $-\rho_0g$. Expanding \cref{eq:pressure-bounds}
gives $(P_{\rm iso}-P_{\rm ad})/P_0=x^2/(2b)+O(x^3)$. For
$\gamma=7/5$ the exact difference at $0.1H_*$ is only $0.13\%$ of
$P_0$. At $1.789H_*$ the isothermal and isentropic pressures are
$0.1672P_0$ and $0.08176P_0$, respectively. Thus redistributing
$8.54\%$ of the total column mass across one level changes the
pressure there by a factor of $2.05$. Above the crossing the
isothermal column has the greater density, and the cumulative
mass difference decreases to zero. The maximum refers to absolute
pressure contrast at fixed base data. Observational discrimination
also depends on uncertainties in pressure, temperature and height.

There is an exact interpretation even when the atmosphere has a
variable lapse rate. Put $T_{\rm ad}(\phi)=T_0-\phi/c_p$ and let
$P_{\rm ad}$ be the corresponding isentropic pressure. Subtracting
the hydrostatic integrals gives
\begin{equation}
 \ln\frac{P(\phi)}{P_{\rm ad}(\phi)}
 =\frac{1}{R}\int_0^\phi \frac{T(\phi')-T_{\rm ad}(\phi')}
      {T(\phi')\,T_{\rm ad}(\phi')}\,\dd\phi',
 \qquad 0<\phi<c_pT_0 .
 \label{eq:pressure-excess}
\end{equation}
If the gas cools no faster than the dry adiabat, the integrand is
nonnegative. Equality of the pressures at one elevated level then
implies that the continuous temperature profile follows the dry
adiabat throughout the layer below it.

For a layer of known geopotential thickness $\phi$, the two boundary
pressures fix one mean temperature. The standard hypsometric equation
for a dry gas \citep[Sec.~3.2.2, p.~70, Eqs.~(3.28)--(3.29)]{wallacehobbs2006}
can be written
\[
 \phi=R\,T_{\rm harm}\ln(P_0/P),\qquad
 T_{\rm harm}=
 \frac{\displaystyle\int_P^{P_0} T(p)\,\dd p/p}{\ln(P_0/P)}
 =\left[\frac{1}{\phi}\int_0^\phi \frac{\dd\phi'}{T(\phi')}\right]^{-1}.
\]
The arithmetic mean in log pressure and the harmonic mean in geopotential
are equal because $\dd\phi=-RT\,\dd\ln P$. Many temperature
profiles have this mean. In moist air the hypsometric equation uses
virtual temperature with the dry-air gas constant.

The 1976 U.S. Standard Atmosphere makes these scales concrete.
At $11\,\mathrm{km}$ geopotential altitude the tabulated pressure is
$22.632\,\mathrm{kPa}$ \citep[Table~I]{isa1976}. Starting at sea level
with $P_0=101.325\,\mathrm{kPa}$ and $T_0=288.15\,\mathrm K$ gives
bounds of $19.818$ and $27.499\,\mathrm{kPa}$. The layer thickness and
boundary pressures give $T_{\rm harm}=250.7\,\mathrm K$ and
$\ln(P/P_{\rm ad})=0.133$. Geopotential altitude is $\phi/g_0$,
and the standard tropospheric gradient of $6.5\,\mathrm{K\,km^{-1}}$
lies between the two limiting gradients \cite{icao,isa1976}.
The standard also contains an inversion. With the base reset to
$20\,\mathrm{km}$, temperature rises from $216.65$ to
$226.65\,\mathrm K$ by $30\,\mathrm{km}$. The standard pressure
there is $1.172\,\mathrm{kPa}$, above the $1.131\,\mathrm{kPa}$
isothermal prediction. The dry-adiabatic lower bound of
$0.673\,\mathrm{kPa}$ still holds. Applying either inference to
a sounding requires information about composition and the
temperature profile through the sampled layer.

\paragraph{Parcel motion and the environmental profile.}
Pressure differences integrate the hydrostatic structure, whereas
buoyancy tests the local entropy gradient. For a small vertical
displacement $\delta h$ a dry pressure-matched parcel that starts
at ambient density has buoyant acceleration $-N^2\delta h$, where
\begin{equation}
 N^2=g\!\left(\frac1\gamma\frac{\dd\ln P}{\dd h}
                -\frac{\dd\ln\rho}{\dd h}\right)
    =\frac{g}{c_p}\frac{\dd\sigma}{\dd h}.
 \label{eq:dry-stability}
\end{equation}
The first term describes the density change on the parcel's adiabat
and the second the change in the environment \cite{ambaum}. In a dry
ideal gas this gives $N^2=(g/T)(g/c_p+\dd T/\dd h)$. Thus the gradient
condition for the lower pressure bound is precisely local dry static
stability, including its neutral limit. The dry isentrope is neutrally
buoyant. The isothermal column in constant gravity has
$N^2=(1-1/\gamma)g/H_*>0$. A temperature inversion can also be
statically stable while allowing pressure to exceed the isothermal
reference at the same height.

In \cref{fig:lapse}, latent heat release leaves the saturated parcel
$8.85\,\mathrm K$ warmer than the dry parcel at $80\,\mathrm{kPa}$.
The height of that pressure level depends on the environmental density.
Even locally the distinction matters. At the example base state, a
saturated parcel with density $0.98\rho_{\rm env}$ would cool at
$(4.7643/0.98)\,\mathrm{K\,km^{-1}}\simeq4.86\,\mathrm{K\,km^{-1}}$.
The pseudo-adiabat describes how a particular parcel responds to an
imposed pressure decrease. Using it to infer environmental pressure
requires a separate physical argument that the surrounding column
follows the same temperature and composition profile.

\paragraph{What sets an outer boundary?}
A free surface adjoining vacuum requires enough potential rise to
exhaust the base enthalpy. A specified exterior pressure sets a
different matching level. For $0<P_{\rm ext}<P_0$ on a single
polytropic isentrope, the potential rise to pressure balance is
\begin{equation}
 \phi_{\rm ext}=w_0\left[1-(P_{\rm ext}/P_0)^{1/b}\right] .
 \label{eq:matching}
\end{equation}
For $\gamma=7/5$ an exterior pressure of $0.01P_0$ terminates a
constant-gravity column at $0.732h_0$. It can therefore shift the
inferred extent appreciably even when it carries little weight.
Near vacuum, departures from the ideal-gas or continuum assumptions
can intervene before the formal zero-temperature surface.

In a spherical field, a radial pressure drop measures
$\int\rho GM r^{-2}\,\dd r$, whereas the total gas mass is
$4\pi\int\rho r^2\,\dd r$. A remote, low-density shell can contribute
little pressure at the base while carrying enough mass to alter the
field. \Cref{eq:spherical-mass} quantifies this effect. At fixed
positive base density and $\gamma=7/5$, the prescribed-field
prediction for the mass grows as $(1-\chi)^{-1/2}$ as the formal
radius diverges. An increase of the self-gravity then changes the
hydrostatic solution itself. In a rotating field the additional
failure mode is geometrical. The equatorial barrier determines
whether the pressure surface can close. The maximum potential on
the supporting surface determines whether gas covers its poles.
The two bases in \cref{fig:confinement} isolate this latter effect
by keeping the external gravitational monopole fixed. Changes in
the body's gravitational multipoles can shift the barrier as well.
An open surface identifies the loss of a closed hydrostatic
configuration. The velocity and mass flux through it require a
dynamical calculation.

\paragraph{Which states should be compared?}
At equal density a frozen exponent matches the slope of the RRG
adiabat at the base, so its pressure error relative to that gas
starts at second order in $\ln(n/n_0)$
(\cref{eq:rrg-error}). The two have base exponent $17/12\simeq1.4167$,
whereas the thermal gas has exponent $1.4036$, obtained by
differentiating \cref{eq:rel-pressure-profile}. Both pressures
therefore initially fall below the thermal value on expansion.
At equal gravitational lapse, the initial slope is controlled by the
enthalpy density. From $\dd P/\dd y=-(\mathcal E+P)$, a model $i$
with the same $P_0,n_0$ as the thermal gas (subscript S) satisfies
\begin{equation}
 \ln\frac{P_i(y)}{P_{\rm S}(y)}
   =\frac{\hat w_{{\rm S},0}-\hat w_{i,0}}{\vartheta_0}\,y+O(y^2).
 \label{eq:lapse-error-slope}
\end{equation}
The coefficient is $+0.1023$ for the RRG and $-0.2977$ for the
fixed-index gas. This accounts for the opposite signs at a small
outward lapse rise in \cref{fig:rrg-profile}. The finite-expansion
values in \cref{tab:rel-matching} further depend on the evolution of
each enthalpy along its adiabat. A pressure comparison at a given
density therefore cannot, by itself, determine the pressure error
at a given gravitational level. Converting that level to a geometric
height additionally requires the field.

\section{Conclusions}
\label{sec:conclusions}

For a globally isentropic ideal gas of fixed composition and constant
heat capacities, the base enthalpy determines the potential rise
the gas can sustain. The pressure, density and temperature follow
from $w+\Psi=\mathrm{constant}$ on the connected region occupied by
the fluid. The isentrope also gives a lower pressure bound for a
broader family of hydrostatic columns whose temperatures stay at or above the
dry adiabat. An isothermal upper bound applies when the
temperature nowhere exceeds its base value. The two bounds can be
used independently. In constant gravity, the largest absolute
difference between the limiting pressures occurs where the two
densities cross. For $\gamma=7/5$ this level is $1.789H_*$ above
the base, where the weights above it differ by $8.54\%$ of the
base pressure.

The physical reach of the barometric law depends on geometry and
boundary data. In an external point-mass field the vacuum radius is
$R_0/(1-\chi)$ for $0<\chi<1$. A tenuous outer region can carry
enough mass to invalidate the prescribed-field approximation as
$\chi$ approaches unity. Under uniform rotation, confinement and
coverage impose separate conditions on the base enthalpy. A smooth, bounded gas layer can cover a spherical base at every latitude only for $\Omega^2R_0^3/(GM)<8/27$. An equipotential base carries the same pressure at all latitudes. Both bases encounter the same outer barrier at fixed equatorial radius, spin and gravitational monopole. These conditions locate possible hydrostatic surfaces. The rate of escape from an open surface is a dynamical question.

Two qualifications govern the choice of a barometric law. A saturated parcel from which condensate falls out conserves dry-air mass. Its temperature change at a given pressure follows from its water and energy budgets, while the height assigned to that pressure depends on the surrounding atmosphere. For a relativistic gas of fixed composition, redshifted specific enthalpy determines which density a specified gravitational level samples. In the example studied here, matching a density and matching a gravitational level can even reverse the ordering of the predicted pressures. Thus a local parcel lapse rate or local adiabatic index supplies only part of the information needed to infer an atmospheric pressure profile.

\section*{Acknowledgements}
I.Sh. and Rafael Grossi are very grateful to A.V. Kochin for the useful discussions at  the early stage of this work. I.Sh. acknowledges partial support from CNPq (Conselho Nacional
de Desenvolvimento Cient\'{i}fico e Tecnol\'{o}gico, Brazil) under grant 305122/2023-1. 

Part of the work described here was carried out at the Jet Propulsion
Laboratory, California Institute of Technology, Pasadena, California,
under a contract with the National Aeronautics and Space Administration.
\textcopyright\ 2026. California Institute of Technology. Government
sponsorship acknowledged.

\begingroup
\fontsize{9.5}{11.1}\selectfont
\setlength{\bibsep}{0.10\baselineskip plus 0.02\baselineskip}
\bibliographystyle{unsrtnat}
\bibliography{references}
\endgroup
\end{document}